\documentclass[sigconf]{acmart}

\usepackage{booktabs}
\usepackage{xspace}
\usepackage{xurl}
\usepackage{array}
\newcolumntype{L}[1]{>{\raggedright\arraybackslash}p{#1}}
\usepackage{tikz}
\usetikzlibrary{arrows.meta,positioning,shapes.geometric,fit,calc,backgrounds}
\usepackage{algorithm}
\usepackage{algpseudocode}

\newcommand{\BQP}{\textsf{BQP}\xspace}
\newcommand{\BPP}{\textsf{BPP}\xspace}
\newcommand{\NP}{\textsf{NP}\xspace}
\newcommand{\PCLASS}{\textsf{P}\xspace}

\setcopyright{none}
\renewcommand\footnotetextcopyrightpermission[1]{}
\begin{document}

\title{Generation of Cryptography Algorithms Using AI Agents}

\author{Ashish Kundu, Ramana Kompella}
\affiliation{%
  \institution{Cisco Research}
  \city{San Jose}
  \state{California}
  \country{USA}}

\begin{abstract}
Designing a new cryptographic algorithm for a stated security requirement, such as resistance to a cryptanalytically relevant quantum computer (CRQC), is today an expert-driven and slow process. This paper introduces \emph{generative cryptography}: the automatic, or semi-automatic, generation of candidate cryptographic algorithms from a stated goal, the hardness assumptions the goal needs, and the hard mathematical problems that support those assumptions. In the semi-automatic mode, AI models act as a \emph{crypto copilot} that assists a human team. We define the elements of a cryptography artifact and describe a discovery pipeline in which assumptions, problems and algorithms are determined or generated and then validated using agentic frameworks, retrieval-augmented generation, fine-tuned models, automated testing, automated theorem proving, adversarial AI agents and human experts. We describe the generation as nineteen steps, from the interpretation of a request to the packaging and documentation of the algorithm, carried out by three cooperating multi-agent systems for generation, for testing and validation, and for patching. Each generated algorithm is represented according to a model of cryptography artifacts, with goals, assumptions and hard problems as graphs. We describe two methods of generative mathematics for finding hard problems, the second based on a problem graph and a partially ordered lattice of problems. We treat quantum-safe cryptography and AI-safe cryptography as separate requirements that depend on the threat model, and we survey machine-learning-based cryptanalysis from 1991 to November 2026. We discuss hallucination and bias as risks at every step. The paper is conceptual: it presents the idea, its structure and its open issues, and does not report an implementation.
\end{abstract}



\maketitle

\section{Introduction}
\label{sec:intro}

\paragraph{Topic.}
This paper introduces \emph{generative cryptography}: the use of generative AI models, together with retrieval over cryptographic and mathematical knowledge, automated reasoning and human expertise, to generate new cryptographic algorithms for a stated security requirement. Our running requirement is resistance to quantum attack, that is, to a cryptanalytically relevant quantum computer (CRQC; the same abbreviation is also commonly expanded as ``cryptographically relevant quantum computer'').

\paragraph{Problem.}
Given a description of what an algorithm must achieve, namely its security requirements, performance requirements, computational model, key type (public-key or secret-key), security notion (for example CPA or CCA security) or special property (for example order-preserving encryption, OPE), and optionally the security hardness it should rest on, produce one or more candidate algorithms that (i)~are new, in the sense that they are not a trivial derivative or an isomorph of an existing algorithm, (ii)~rest on explicit hardness assumptions and on mathematical problems that support them, and (iii)~are tested, proved and validated, automatically or with the help of a human team.

The problem makes the chain from goal to assumption to problem to algorithm explicit, and asks how assumptions and problems can be classified, related and combined (Sections~\ref{sec:elements} and~\ref{sec:details}). It treats assumptions and problems as objects to be selected or generated, and not only algorithms, and it separates quantum-safe and AI-safe requirements, which need not coincide (Sections~\ref{sec:quantum} and~\ref{sec:aisafe}). The standardized post-quantum algorithms rest on a small number of mathematical approaches: NIST selected HQC as a backup because it rests on a different mathematical approach than ML-KEM~\cite{nisthqc2025}. Assumptions can also weaken. In July 2026 an AI-assisted attack halved the effective key strength of HAWK, a post-quantum signature candidate, and the HAWK team withdrew it from NIST's process~\cite{anthropic2026crypto,nistround3sigs}. A tool that can propose alternatives, and harden an algorithm after an attack, addresses a real need.

\paragraph{Closest prior work.}
Prior work has mostly used AI \emph{against} cryptography: machine-learning cryptanalysis of ciphers, lattice problems and side channels, and, since 2025, LLM agents that attack cryptographic schemes (Section~\ref{sec:aisafe}). A second line applies computer-aided and AI-based proving and testing to \emph{existing} algorithms~\cite{barbosa2021,li2024dltp,wang2023testing}. A third line studies the security of cryptographic \emph{code} generated by LLMs~\cite{manolov2026cipher,elsayed2026rust}. Search-based design of cryptographic components exists~\cite{ascone2025evolutionary}. In the works we surveyed, we did not find an approach that generates new algorithms from a goal through explicit assumptions and problems with the validation described here. Section~\ref{sec:related} gives the expanded discussion.

\paragraph{Our approach.}
We structure the work as a pipeline (Figure~\ref{fig:pipeline}). The goal is recorded, hardness assumptions and supporting problems are provided or determined, candidate algorithms are generated, and the candidates are validated for correctness and, where required, quantum safety. Validation uses agentic frameworks, retrieval over research articles, books and blogs, fine-tuned models, automated testing, automated theorem proving, AI agents acting as attackers, and human experts. Two methods of generative mathematics supply the hard problems. The artifacts that the pipeline takes in and produces are described by the facets, graph representations and lifecycle of a model of cryptography artifacts\cite{kundu2026modelcryptographyartifacts}. The system runs in an automatic mode or in a semi-automatic mode in which it acts as a crypto copilot. The detailed generation process has nineteen steps and is carried out by three multi-agent systems, for generation, for testing and validation, and for patching (Sections~\ref{sec:generation} and~\ref{sec:mas}).

\paragraph{Contributions.}
\begin{itemize}
  \item The concept of generative cryptography, with a definition of the cryptography artifact and the scope of this paper (algorithms, extendable to protocols and ciphersuites; implementations excluded).
  \item A discovery pipeline from goal through assumptions and problems to validated candidate algorithms, with validation that may run sequentially, in parallel or iteratively, but must converge.
  \item A nineteen-step generation process, from the interpretation of a request to the packaging and documentation of the algorithm, and a multi-agent framework that carries it out: master agents determine a graph of agents, with separate multi-agent systems for generation, for testing and validation, and for patching.
  \item An integration of the pipeline with the facets, graph representations, consistency checks and security states of a model of cryptography artifacts, applied to generation, validation and hardening.
  \item Two methods of generative mathematics for discovering hard problems, including a problem graph and a lattice of problems.
  \item A treatment of quantum-safe and AI-safe hardness assumptions as separate, threat-model-dependent requirements, with a criterion relative to \BQP.
  \item A crypto-copilot design: inputs, outputs, operating modes, explainability, adversarial AI agents, key-material selection, configurations, and threat-driven generation and hardening.
  \item A survey of machine-learning-based cryptanalysis from 1991 to November 2026, and a discussion of hallucination and bias.
\end{itemize}

\section{A Practical Example}
\label{sec:example}

We give two illustrative scenarios. They show how the pieces fit together; they are not results.

\paragraph{Scenario A: a new algorithm for a post-quantum requirement.}
A team needs a public-key algorithm for data with a long confidentiality lifetime and wants quantum resistance. Table~\ref{tab:example-input} shows how the team would state this to the copilot.

\begin{table}[t]
\caption{Illustrative input for Scenario A.}
\label{tab:example-input}
\small
\begin{tabular}{@{}p{2.5cm}p{4.9cm}@{}}
\toprule
\textbf{Field} & \textbf{Example value} \\
\midrule
Description & Public-key encryption for data with a long confidentiality lifetime \\
Security hardness & Not provided (to be determined) \\
Computational model & Classical and CRQC adversaries \\
Security requirements & CCA security; quantum resistance \\
Performance requirements & Stated by the team \\
Key type & Public-key \\
OPE properties & Not required \\
\bottomrule
\end{tabular}
\end{table}

Because no hardness is provided, the copilot determines assumptions and problems. It consults its whitelist and blacklist of problems, kept as a directed graph (Section~\ref{sec:details}), and screens candidates against the \BQP-relative criterion of Section~\ref{sec:quantum}. It selects a subgraph of problems as the composite hardness assumption and generates candidate algorithms. Automated tests, automated theorem proving, adversarial AI agents and human experts then validate the candidates. Failures are fixed automatically or with a human, and the loop repeats until the validations converge. Because the algorithm is designed to be post-quantum, the quantum-safety validation of step~5 follows. The output is one or more candidate algorithms with explanations of why each statement was included and why the algorithm resists the stated adversaries.

\paragraph{Scenario B: hardening after an attack.}
After a published attack on a candidate scheme, such as the HAWK result above~\cite{anthropic2026crypto}, the team supplies the threat, the vulnerability and a forensic analysis of the attack as input. The copilot either generates a replacement algorithm or hardens the existing one, and re-validates it through the same loop.

\section{Elements of a Cryptography Artifact}
\label{sec:elements}

\paragraph{Definition.}
A \emph{cryptography artifact} is an entity that embodies one or more cryptographic primitives in the form of algorithms, protocols, ciphersuites, or implementations of one or more of these.

\paragraph{The model of cryptography artifacts.}
We use the model of cryptography artifacts of~\cite{kundu2026modelcryptographyartifacts}. The model describes an artifact by twelve \emph{facets}: goals, hard problems, assumptions, algorithm, protocol, ciphersuite, configuration, implementation, provider-side, deployer-side and consumer-side configuration, and preconditions and postconditions. It adds nine further aspects (origin and assurance, composability, agility, hybrid use, quantum safety and AI-adversarial cryptanalysis among them), represents structure with eight graphs, and places an artifact in a lifecycle with operational and security states. It also treats the elements on which an artifact depends, such as entropy sources, other cryptography artifacts, compliance and export policies, and AI models, as artifacts in their own right. The model distinguishes a \emph{primitive}, which is defined by what it is to achieve and the hard problems it rests on, from an \emph{algorithm}, which is a specific realization of a primitive.

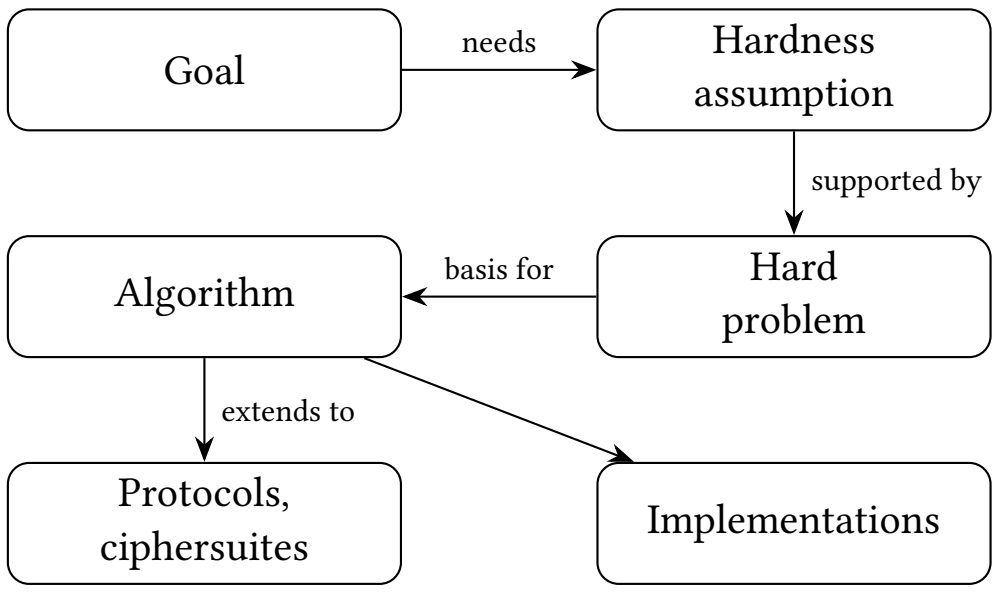
\begin{figure}[t]
\centering
\begin{tikzpicture}[font=\small, >=Stealth,
  box/.style={draw, rounded corners, align=center, minimum width=2.6cm, minimum height=8mm, inner sep=2pt}]
\node[box] (goal) at (0,0) {Goal};
\node[box] (ass) at (3.9,0) {Hardness\\assumption};
\node[box] (alg) at (0,-1.5) {Algorithm};
\node[box] (prob) at (3.9,-1.5) {Hard\\problem};
\node[box] (pc) at (0,-3.0) {Protocols,\\ciphersuites};
\node[box] (imp) at (3.9,-3.0) {Implementations};
\draw[->] (goal) -- node[above, font=\scriptsize] {needs} (ass);
\draw[->] (ass) -- node[right, font=\scriptsize] {supported by} (prob);
\draw[->] (prob) -- node[above, font=\scriptsize] {basis for} (alg);
\draw[->] (alg) -- node[right, font=\scriptsize] {extends to} (pc);
\draw[->] (alg) -- (imp);
\end{tikzpicture}
\caption{Elements of a cryptography artifact. This paper concerns the goal, the hardness assumption, the hard problem and the algorithm. Protocols and ciphersuites built on the algorithm are an extension of the approach, and implementations are not part of this paper.}
\Description{A diagram with boxes for goal, hardness assumption, hard problem and algorithm connected by arrows, with arrows from the algorithm to protocols and ciphersuites and to implementations.}
\label{fig:elements}
\end{figure}

\paragraph{Scope.}
This paper concerns cryptographic \emph{algorithms}. The approach can be extended to protocols and ciphersuites built on those algorithms. Implementations are not part of this paper (Figure~\ref{fig:elements}).

\paragraph{Elements.}
Table~\ref{tab:elements} lists the elements of an algorithm-level artifact, following the discovery pipeline of Section~\ref{sec:details}, and the facets and graphs of the model that represent them.

\begin{table}[t]
\caption{Elements of an algorithm-level cryptography artifact.}
\label{tab:elements}
\small
\setlength{\tabcolsep}{3pt}
\begin{tabular}{@{}L{1.6cm}L{3.7cm}L{1.9cm}@{}}
\toprule
\textbf{Element} & \textbf{Description} & \textbf{Model} \\
\midrule
Goal & What the algorithm must achieve: security, performance, computational model, key type, security notion (CPA, CCA), properties such as OPE & Facet 1; goals graph \\
Hardness assumption & The assumption the algorithm's security rests on, for example a computational hardness assumption; provided or determined & Facet 3; graphs 2 and 3 \\
Hard problem & The mathematical problem or problems that support one or more assumptions & Facet 2; graph 3 \\
Algorithm & The generated or discovered algorithm, built from the goal, assumptions and problems & Facet 4; graph 4 \\
Reductions, proofs, evidence & Reductions and evidence for the assumption; proofs for the problem and for the algorithm; efficiency shown by experiments & Test results; quantum safety \\
\bottomrule
\end{tabular}
\end{table}

\paragraph{Graphs and dependent artifacts.}
At the algorithm level the following graphs of the model apply (Table~\ref{tab:graphs}). The \emph{goals graph} breaks a goal into subgoals, including performance and policy goals, the quantum-safety and AI-safety goals, and the deployment context. The \emph{threat assumptions graph} records the threats assumed, and the \emph{trust assumptions graph} records what is trusted and what is not; the model shows these as one graph, and we keep them as two. The \emph{hardness assumptions graph} connects goals and subgoals to the hard problems they rest on, which are computational or information-theoretic, to \emph{configured} hard problems (a hard problem with a chosen parameter set), and to \emph{hard problems yet to be determined}, a placeholder for a goal whose supporting problem is not yet known. The \emph{primitive composition graph} records how an algorithm is built from the elements of the preceding graphs and from other mathematical elements, such as the group or lattice over which it operates. The \emph{dependency graph} records the dependent artifacts of the algorithm, including its entropy source and its configuration. These graphs complement the control flow and data flow graphs of an algorithm, which show how it executes and how data moves through it. The graphs for protocols and ciphersuites (composition and interaction graphs) apply to the extension of Section~\ref{sec:protocols}. An algorithm that generates keys assumes that its random inputs are unpredictable, so entropy appears among its assumptions (facet 3); other primitives that it takes for granted appear there too.

\begin{table}[t]
\caption{Graphs of the model~\cite{kundu2026modelcryptographyartifacts} used for algorithms, and the generation steps of Section~\ref{sec:generation} that build each. Graph 2 of the model is kept here as two graphs.}
\label{tab:graphs}
\small
\setlength{\tabcolsep}{3pt}
\begin{tabular}{@{}L{1.9cm}L{3.6cm}L{1.7cm}@{}}
\toprule
\textbf{Graph} & \textbf{Nodes and edges} & \textbf{Steps} \\
\midrule
1. Goals & Goals and subgoals, including performance, policy, quantum-safety and AI-safety goals and the deployment context; goal--subgoal relation & 1 \\
2a. Threat assumptions & Threats; applies-to relation to goals or components & 3 \\
2b. Trust assumptions & Trust and auditability assumptions; applies-to relation & 3 \\
3. Hardness assumptions & Goals, subgoals, computational or information-theoretic hard problems, configured hard problems, hard problems yet to be determined; relation from a goal or subgoal to the problem it rests on & 2, 4, 7 \\
4. Primitive composition & Elements of the preceding graphs and other mathematical elements; composed-of & 12 \\
Dependency & Dependent artifacts, including the entropy source and the configuration; depends-on & 7, 12 \\
\end{tabular}
\end{table}

A hardness assumption is generally not proved. It is supported by reductions to other problems and by evidence such as the absence of known efficient attacks. We therefore speak of ``reductions and evidence for the assumption'' and of proofs for the problem's relationships and for the algorithm.

\section{Quantum-Safe Cryptography}
\label{sec:quantum}

\paragraph{The threat.}
A CRQC is a quantum computer of sufficient size and fault tolerance to break today's public-key cryptography using Shor's algorithm~\cite{mattsson2021}. NIST's glossary uses the term ``cryptanalytically relevant quantum computer''~\cite{nistglossarycrqc}; the same abbreviation is also commonly expanded as ``cryptographically relevant quantum computer''. Shor's algorithm solves factoring and discrete logarithms in polynomial time on a quantum computer, which breaks widely used public-key schemes~\cite{shor1997}. Grover's algorithm gives a generic quantum search speedup~\cite{grover1996} and affects symmetric cryptography much less severely than Shor's algorithm affects public-key cryptography~\cite{mattsson2021}. For this paper we refer only to quantum computing and to the CRQC.

\paragraph{Public background: post-quantum standards.}
NIST's post-quantum process published FIPS~203, 204 and 205 on 13~August 2024, derived from CRYSTALS-Kyber, CRYSTALS-Dilithium and SPHINCS+. It selected FALCON for FIPS~206, which was in development on the page we consulted, and selected HQC on 11~March 2025~\cite{nistpqc}. Table~\ref{tab:nist} summarizes this. HQC is a code-based key encapsulation mechanism intended as a backup to ML-KEM; when it announced the selection, NIST planned a draft standard about a year later and a final standard in 2027~\cite{nisthqc2025}.

\begin{table}[t]
\caption{NIST post-quantum standards and selections~\cite{nistpqc,nisthqc2025}.}
\label{tab:nist}
\small
\setlength{\tabcolsep}{3pt}
\begin{tabular}{@{}p{1.8cm}p{2.5cm}p{1.9cm}p{1.5cm}@{}}
\toprule
\textbf{Item} & \textbf{Based on} & \textbf{Purpose} & \textbf{Status} \\
\midrule
FIPS 203 (ML-KEM) & CRYSTALS-Kyber (module lattices) & Key encapsulation & Published Aug 2024 \\
FIPS 204 (ML-DSA) & CRYSTALS-Dilithium (module lattices) & Signatures & Published Aug 2024 \\
FIPS 205 & SPHINCS+ (hash-based) & Signatures & Published Aug 2024 \\
FIPS 206 & FALCON & Signatures & In development \\
HQC & Error-correcting codes & Key encapsulation & Selected Mar 2025 \\
\bottomrule
\end{tabular}
\end{table}

\paragraph{A criterion relative to BQP.}
A quantum-safe hardness assumption must hold against classical and quantum computers alike. In complexity terms, \PCLASS and \BPP are the classes of problems efficiently solvable by deterministic and randomized classical algorithms, and \BQP is the class efficiently solvable by a quantum computer with bounded error. Shor's algorithm places factoring and discrete logarithms in \BQP, which is why they are not quantum-safe~\cite{shor1997}. Our criterion is that the problem behind the assumption should be believed to lie outside both \BPP and \BQP, with no known efficient quantum algorithm. We use this as a \emph{screening criterion}, not a guarantee, for three reasons.
First, \NP-hardness is neither necessary nor sufficient. Whether \NP is contained in \BQP is open; relative to an oracle it is not~\cite{bbbv1997}, but that does not settle the unrelativized question. Conversely, the problems behind many post-quantum assumptions are not known to be \NP-hard.
Second, complexity classes describe worst-case decision problems, whereas cryptography needs average-case hardness. Regev's learning-with-errors result gives a quantum reduction from worst-case lattice problems to an average-case problem, which is an example of a reduction supporting an assumption~\cite{regev2009}.
Third, membership in a class is a statement about asymptotics and says nothing about concrete parameters.
If the complexity class of an assumption is unknown, the copilot asks other agents or humans to establish its computational hardness.

\paragraph{Recent developments that affect assumptions.}
Three recent items show why assumptions must be revisited. (i)~In July 2026 Anthropic reported that an AI model found an improved attack on HAWK, halving its effective key size, and the HAWK team withdrew it from NIST's additional-signatures process~\cite{anthropic2026crypto,nistround3sigs}. HAWK was a candidate, not a standard. (ii)~Anthropic released four lattice-cryptography papers with a Lean~4 formalization in November 2026, reported as 30~November. The lead paper gives quasi-polynomial-time quantum algorithms for certain integral and module lattice problems. Anthropic states that the results are asymptotic and not practical for the ML-KEM and ML-DSA parameter sets~\cite{anthropic2026lattice}. The papers are days old and have not been peer reviewed, and independent assessments were still emerging when this paper was written. (iii)~A single-author preprint of May 2026 claims a polynomial-time quantum attack on Module-LWE over power-of-two cyclotomics~\cite{luo2026modulelattice}. This claim is \emph{unconfirmed}: we found no independent confirmation, and the preprint does not report peer review.

\paragraph{Information-theoretic algorithms.}
Information-theoretic cryptographic algorithms also exist. Their security does not rest on a computational hardness assumption, and they are generally quantum-safe. The screening criterion above applies to computational assumptions. The hard problems of the model are computational or information-theoretic~\cite{kundu2026modelcryptographyartifacts}.

\paragraph{Recording quantum safety.}
The model records quantum safety as an aspect of an artifact: whether the hard problems it rests on (hardness assumptions graph) are believed to resist quantum attack. For a composed artifact this is recorded per component~\cite{kundu2026modelcryptographyartifacts}. The quantum-safety validation of the pipeline (step~5) supplies this record.

\section{AI-Safe Cryptography}
\label{sec:aisafe}

\paragraph{Definition.}
AI-safe cryptography refers to cryptographic algorithms that no AI system can cryptanalyze. No formal definition of this notion exists yet.

\paragraph{AI-safe hardness assumption.}
A related requirement applies to the hardness assumption itself. A hardness assumption is \emph{AI-safe} if it cannot be solved by AI-driven cryptanalysis or by an AI-driven solution of the underlying mathematics, and it cannot be weakened, by either, into a problem that a classical computer, a quantum computer or an AI-based system could then solve. Where AI-safe cryptography is required, it presupposes an AI-safe assumption. AI safety and quantum safety are, however, separate requirements and may differ. Depending on the threat model, namely where an algorithm will be used and what it will protect, a design may need an AI-safe assumption, a quantum-safe assumption, both, or only one of them.

\paragraph{Recording AI-adversarial cryptanalysis.}
The model records, as an aspect of an artifact, the state of AI-based cryptanalysis against it, including known attacks and results, with the date of the record. This is the evidence that the hardness phase of the artifact's lifecycle keeps under review~\cite{kundu2026modelcryptographyartifacts}. The survey below is a source of such records.

\paragraph{Survey of machine-learning-based cryptanalysis.}
Table~\ref{tab:timeline} lists the works we surveyed, from 1991 to November 2026. Descriptions follow what each source reports; we do not assess their results independently.

\begin{table*}[t]
\caption{Timeline of machine-learning and AI-based cryptanalysis, 1991 to 30 November 2026. Results are as reported by the cited sources.}
\label{tab:timeline}
\small
\begin{tabular}{@{}p{1.3cm}p{3.6cm}p{12cm}@{}}
\toprule
\textbf{Year} & \textbf{Work} & \textbf{What the source reports} \\
\midrule
1991 & Rivest~\cite{rivest1991} & Survey of the relationship between cryptography and machine learning, and how each field can influence the other \\
2012 & Alani~\cite{alani2012} & Neural-network cryptanalysis of DES and Triple-DES \\
2016 & Abadi \& Andersen~\cite{abadi2016} & Neural networks learn to protect communications from a neural eavesdropper without being given a specific algorithm (adversarial neural cryptography; a defender-side setting) \\
2016 & Maghrebi et al.~\cite{maghrebi2016} & Deep-learning profiling for side-channel attacks on unprotected and protected cryptographic implementations \\
2019 & Gohr~\cite{gohr2019} & Neural distinguishers for round-reduced Speck32/64; with a key-search policy, reduces the remaining security of 11-round Speck32/64 to roughly 38 bits \\
2021 & Benamira et al.~\cite{benamira2021} & Analysis of what Gohr's neural distinguishers learn \\
2022 & Bao et al.~\cite{bao2022} & Improved 12-round and first practical 13-round key-recovery attacks on Speck32/64; extension to Simon32/64 \\
2022 & SALSA~\cite{wenger2022salsa} & Transformer-based attack on LWE; recovers secrets for small-to-mid-size instances with sparse binary secrets \\
2023 & SALSA PICANTE~\cite{li2023picante} & Recovers sparse binary secrets in dimensions up to 350 with larger Hamming weights \\
2023 & SALSA VERDE~\cite{li2023verde} & Attacks sparse binary, ternary and narrow Gaussian secrets, with dimensions up to 512 \\
2024 & SALSA FRESCA~\cite{stevens2025fresca} & Angular embeddings and pre-training for ML attacks on LWE \\
2025 & NoMod~\cite{bassotto2025nomod} & White-box attack on Module-LWE that treats modular wrap-around as noise; reports secret recovery for small Kyber-style configurations \\
2025 & SCA-GPT~\cite{zhou2025scagpt} & LLM agent with retrieval and tools for automated side-channel analysis \\
Jan 2026 & KryptoPilot~\cite{liu2026kryptopilot} & Knowledge-augmented LLM agent for cryptographic capture-the-flag exploitation \\
Jul 2026 & Anthropic~\cite{anthropic2026crypto} & An AI model, with substantial human validation, found an improved attack on HAWK (effective key size halved) and a faster attack on 7-round AES-128; neither affects production systems \\
Jul 2026 & CryptanalysisBench~\cite{fluri2026cryptanalysisbench} & 191 tasks verified by security games; five frontier models broke 65\%--86\% of schemes with known practical breaks; authors report new breaks of SpoC and KINDI \\
Oct 2026 & CSA note~\cite{csa2026horizon} & Argues that AI cryptanalysis weakens confidence in newer, less-reviewed schemes (non-peer-reviewed research note) \\
Nov 2026 & MechCrypto~\cite{wang2026mechcrypto} & Agent campaign over 119 first-round candidates of the NGCC competition; authors report 115 principal findings (preprint) \\
Nov 2026 & Anthropic lattice papers~\cite{anthropic2026lattice} & AI-discovered quasi-polynomial quantum algorithms for structured lattice problems; asymptotic and not practical for ML-KEM and ML-DSA parameters, per the authors; not an ML attack on a cipher, and included as AI-discovered mathematics \\
\bottomrule
\end{tabular}
\end{table*}

The survey spans five kinds of target. \emph{Reduced-round block ciphers} were attacked with neural distinguishers~\cite{gohr2019,benamira2021,bao2022}. \emph{Lattice problems} were attacked with transformer-based secret recovery~\cite{wenger2022salsa,li2023picante,li2023verde,stevens2025fresca,bassotto2025nomod}. \emph{Implementations} were attacked through deep-learning side-channel analysis~\cite{maghrebi2016,zhou2025scagpt}; we include these as context although implementations are outside the scope of this paper. \emph{Designs and candidates} are now attacked by LLM agents~\cite{liu2026kryptopilot,fluri2026cryptanalysisbench,wang2026mechcrypto}. Finally, \emph{mathematical structure} has been attacked by AI-discovered results~\cite{anthropic2026crypto,anthropic2026lattice}.

The trend in the table is from learning-based distinguishers on toy or reduced targets toward agents that read source code and literature and attack candidate designs. This is why generative cryptography treats the AI-safe requirement as a first-class input to the pipeline, and why it includes adversarial AI agents among its validators (Section~\ref{sec:details}).

\section{Overview of Generative Cryptography}
\label{sec:overview}

\paragraph{Operating modes.}
In the \emph{automatic} mode the system takes the inputs below and produces candidates without human intervention in the loop. In the \emph{semi-automatic} mode, the \emph{crypto copilot}, the system assists a human team: the cryptographers outline the design, review the explanations, resolve unsettled questions, and take part in validation.

\paragraph{Inputs and outputs.}
The user may give only a simple input, on the goals and the type of data needed, and the system generates everything else. Further information from the user is used as the user directs: as a requirement of higher priority, as guidance, or with no priority. Table~\ref{tab:inputs} lists the inputs. The output is one or more candidate cryptographic algorithms.

\begin{table}[t]
\caption{Inputs to the system.}
\label{tab:inputs}
\small
\begin{tabular}{@{}p{2.4cm}p{5.0cm}@{}}
\toprule
\textbf{Input} & \textbf{Notes} \\
\midrule
Description & Of the goal \\
Security hardness & Optional; otherwise determined \\
Computational model, properties & Of the adversary and the setting \\
Security requirements & For example quantum resistance, AI safety \\
Performance requirements & Stated by the team \\
Key type & Public-key or secret-key \\
Security notion & CPA or CCA security \\
Special properties & For example OPE (order-preserving encryption~\cite{agrawal2004,boldyreva2009}) \\
Algorithm properties & Rules, pre-conditions, post-conditions, contracts around operations \\
Design outline & Optional: a cryptographer's outline, a high-level control flow graph, a data flow graph, guidance on preventing side-channel attacks at the design level \\
Threat information & Threats, vulnerabilities in existing algorithms and systems, forensic analysis after a cryptanalytic attack \\
Purpose & Only entropy, or protection of data or an entity such as a root of trust \\
Data or message & Kind and structure \\
Security type & Confidentiality, integrity, authenticity, or a combination \\
Trust and threat model & What is trusted and what is not \\
Parameter lengths & Key sizes; multiple lengths of security parameters \\
Malleability & Malleable or non-malleable \\
Use cases & Known and practical use cases \\
Deployment context & Computational and systemic context; how it is to be implemented and run \\
\bottomrule
\end{tabular}
\end{table}

The properties and design information may be provided up front or as a chain of thought during the interaction.

\begin{figure*}[t]
\centering
\begin{tikzpicture}[font=\footnotesize, >=Stealth,
  box/.style={draw, rounded corners, align=center, minimum width=3.3cm, minimum height=9mm, inner sep=3pt},
  big/.style={draw, rounded corners, align=center, minimum width=3.6cm, minimum height=2.0cm, inner sep=3pt}]
\node[big] (inp) at (0,0) {Requirements and\\properties\\(Table~\ref{tab:inputs})};
\node[box] (human) at (0,-2.6) {Human crypto team\\(semi-automatic mode)};
\node[box] (kb) at (5,2.2) {Knowledge: retrieval corpus\\and problem graph\\(whitelist, blacklist)};
\node[box] (gen) at (5,0) {Generation agents\\and fine-tuned models};
\node[box] (expl) at (5,-2.2) {Explainer};
\node[big, minimum width=4.4cm] (val) at (10,0) {Validators:\\automated tests;\\theorem proving (incl. AI-based);\\adversarial AI agents;\\control-flow-graph check (RL)};
\node[box] (hv) at (10,-2.6) {Human experts};
\node[box] (out) at (14.9,0) {Candidate\\algorithms and\\explanations};
\draw[->] (inp) -- (gen);
\draw[->] (kb) -- (gen);
\draw[->] ([yshift=3mm]gen.east) -- ([yshift=3mm]val.west);
\draw[->] ([yshift=-3mm]val.west) -- ([yshift=-3mm]gen.east);
\draw[->] (val) -- (out);
\draw[->] (gen) -- (expl);
\draw[->] (expl.south) -- ++(0,-0.9) -| (out.south);
\draw[<->] (human) -- (inp);
\draw[<->] (human) -- (expl);
\draw[<->] (hv) -- (val);
\end{tikzpicture}
\caption{Architecture of the crypto copilot. The generator and the validators exchange candidates and fixes until their results converge.}
\Description{A block diagram. Requirements and a knowledge layer feed generation agents. Generation agents and validators exchange candidates and fixes. Validators and an explainer feed the output of candidate algorithms with explanations. Human experts connect to the validators, and a human team connects to the inputs and the explainer.}
\label{fig:architecture}
\end{figure*}
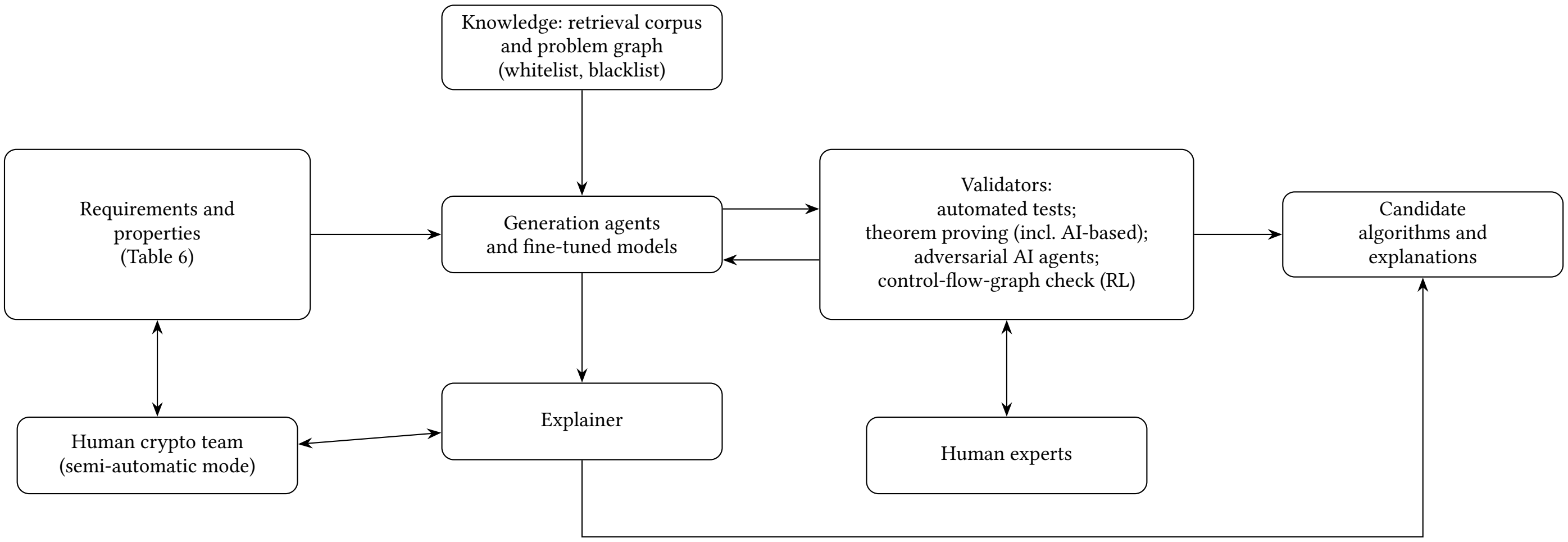

\paragraph{Architecture.}
Figure~\ref{fig:architecture} shows the components: a knowledge layer (retrieval and the problem graph), generation agents and models, validators, an explainer, and the human team. Section~\ref{sec:mas} describes how they are realized as three multi-agent systems.

\paragraph{Novelty.}
A generated algorithm counts as \emph{novel} if it is not a trivial derivative or an isomorph of an existing algorithm, where an isomorph is an algorithm structurally equivalent to an existing one up to renaming or reparameterization.

\section{Details}
\label{sec:details}

\subsection{The discovery pipeline}
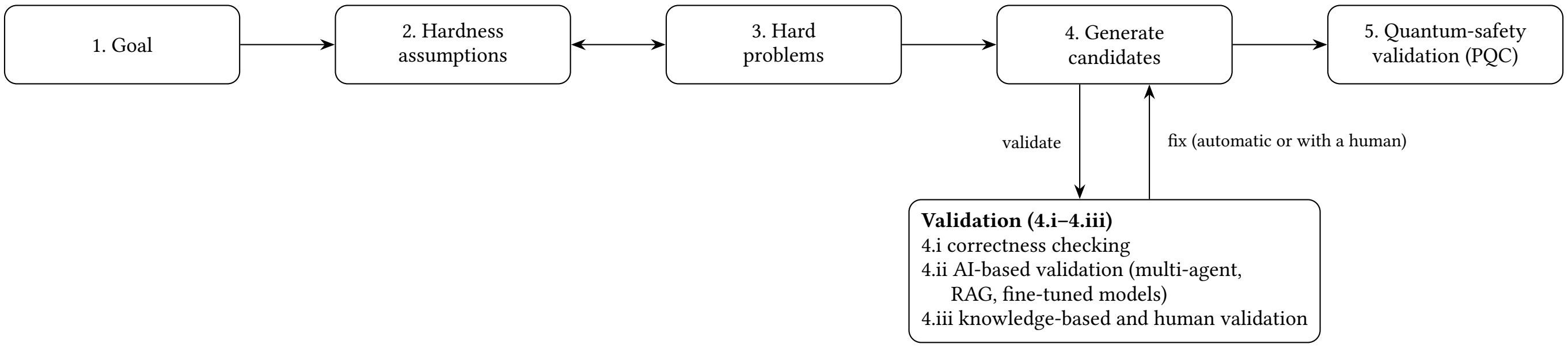
\begin{figure*}[t]
\centering
\begin{tikzpicture}[font=\footnotesize, >=Stealth,
  box/.style={draw, rounded corners, align=center, minimum width=2.6cm, minimum height=9mm, inner sep=3pt}]
\node[box, minimum width=2.7cm] (g) at (0,0) {1. Goal};
\node[box, minimum width=2.7cm] (a) at (3.8,0) {2. Hardness\\assumptions};
\node[box, minimum width=2.7cm] (p) at (7.6,0) {3. Hard\\problems};
\node[box, minimum width=2.7cm] (c) at (11.4,0) {4. Generate\\candidates};
\node[box, minimum width=2.7cm] (q) at (15.2,0) {5. Quantum-safety\\validation (PQC)};
\draw[->] (g) -- (a);
\draw[<->] (a) -- (p);
\draw[->] (p) -- (c);
\draw[->] (c) -- (q);
\node[draw, rounded corners, align=left, inner sep=4pt] (v) at (11.4,-2.6) {%
\textbf{Validation (4.i--4.iii)}\\
4.i\ correctness checking\\
4.ii\ AI-based validation (multi-agent,\\
\hspace*{1.4em}RAG, fine-tuned models)\\
4.iii\ knowledge-based and human validation};
\draw[->] ([xshift=-4mm]c.south) -- ([xshift=-4mm]v.north);
\draw[->] ([xshift=4mm]v.north) -- ([xshift=4mm]c.south);
\node[font=\scriptsize, anchor=east] at ([xshift=-5mm, yshift=-0mm]$(c.south)!0.5!(v.north)$) {validate};
\node[font=\scriptsize, anchor=west] at ([xshift=5mm]$(c.south)!0.5!(v.north)$) {fix (automatic or with a human)};
\end{tikzpicture}
\caption{The discovery pipeline. Assumptions are determined first and then the problems that fit them; the copilot can be instructed to reverse this order. Validation may run sequentially, in parallel or iteratively, and must converge.}
\Description{A left-to-right pipeline of five boxes: goal, hardness assumptions, hard problems, generate candidate algorithms, and quantum-safety validation. The assumptions and problems boxes are joined by a two-way arrow. Below the generation box, a validation box lists four sub-steps with arrows going down for validate and up for fix.}
\label{fig:pipeline}
\end{figure*}

The pipeline (Figure~\ref{fig:pipeline}, Algorithm~\ref{alg:pipeline}) has five steps.

\begin{enumerate}
  \item \textbf{Goal.} Take as input the goal of the cryptographic algorithm.
  \item \textbf{Hardness assumptions.} Take as input, or determine, the hard mathematical assumptions.
  \item \textbf{Hard problems.} Take as input, or determine, the hard mathematical problems that support one or more of the assumptions.
  \item \textbf{Generation and validation.} Generate or discover cryptographic algorithms from the goal, the assumptions and the problems. Validate the generated algorithms:
  \begin{enumerate}
    \item[4.i] \emph{Correctness checking:} check that each algorithm is correct;
    \item[4.ii] \emph{AI-based validation:} validate with an agentic framework of multiple cooperating agents, retrieval-augmented generation (RAG), fine-tuned models, or a combination of these;
    \item[4.iii] \emph{Knowledge-based and human validation:} validate against research papers, books and knowledge bases, and with input from human experts.
  \end{enumerate}
  \item \textbf{Quantum-safety validation.} If the algorithm is designed to be post-quantum, validate its quantum-safety properties: reductions and evidence for the assumption, proofs for the problem and for the algorithm, and efficiency using experimental results.
\end{enumerate}

Steps 2 and 3 are taken in sequence: first the hardness assumptions are found, then the hard problems that fit those assumptions, and the assumptions are finalized. This ordering can be reversed if the crypto copilot is instructed to do so, in which case the problems are found first and the assumptions afterwards.

The validations of step 4 can run sequentially, in parallel or iteratively, but they must converge. Parallel and iterative execution serve efficiency.

\begin{algorithm}[t]
\caption{Generative discovery of a cryptographic algorithm.}
\label{alg:pipeline}
\begin{algorithmic}[1]
\Require Goal (description, security and performance requirements, computational model, key type, security notion, properties); optionally assumptions, problems, design outline, contracts
\State Record the goal
\State Provide or determine hardness assumptions, then the hard problems that fit them (the copilot can be instructed to reverse this order)
\State Finalize the assumptions
\State Generate one or more candidate algorithms from the goal, assumptions and problems
\Repeat
  \State Validate the candidates by correctness checking (4.i), AI-based validation (4.ii) and knowledge-based and human validation (4.iii), running these sequentially, in parallel or iteratively
  \State Fix defects automatically or with a human
\Until{the validations converge}
\If{the algorithm is designed to be post-quantum}
  \State Validate quantum safety: reductions and evidence for the assumption, proofs for the problem and the algorithm, efficiency by experiments
\EndIf
\State Output the candidate algorithms with explanations
\end{algorithmic}
\end{algorithm}

\paragraph{Representation of the pipeline's artifacts.}
Each step records its result in a graph of the model~\cite{kundu2026modelcryptographyartifacts} (Table~\ref{tab:graphs}); Section~\ref{sec:generation} gives the detailed steps. Step~1 records the goal and its subgoals in the goals graph. Step~2 records the hardness assumptions, and the assumed threats and trusted parts in the threat assumptions graph and the trust assumptions graph, together with the entropy and primitive assumptions of facet~3. Step~3 records the hard problems, computational or information-theoretic, in the hardness assumptions graph. A goal whose supporting problem is not yet known is a \emph{hard problem yet to be determined}; this is the state of a goal when the assumptions are fixed but step~3 has not yet matched a problem to them, or the reverse when the order is reversed. Step~4 generates the algorithm and records it, with its configuration and entropy source, in the primitive composition graph and the dependency graph. Step~5 records, per component, whether the algorithm is quantum-safe, the aspect that the model calls quantum safety. The graphs describe one artifact from different sides, so they are checked against each other (Section~\ref{sec:testing}).

\subsection{Hardness assumptions}
Cryptographic algorithms rest on hardness assumptions such as computational hardness. In one embodiment the hardness is provided. In another, the system generates a computational hardness from the given context, the requirements and the computational model. For a quantum-resistant algorithm, the system applies the criterion of Section~\ref{sec:quantum} (the problem is believed outside \BPP and \BQP), and when the class is unknown it asks other agents or humans to establish the hardness. The assumption should also be AI-safe when the threat model requires it (Section~\ref{sec:aisafe}). The assumption is recorded in the hardness assumptions graph and, while no problem supports it yet, appears there as a hard problem yet to be determined. The hardness may be computational or information-theoretic.

\subsection{Generative mathematics for discovering problems}
\paragraph{Method 1: generative mathematics for cryptography.}
This method discovers or generates mathematical problems that are hard for both classical and quantum computers.
\begin{enumerate}
  \item Identify mathematical problems that are hard for both classical and quantum computers.
  \item Determine the practical mathematical problems from this set.
  \item Determine the problems that have a hard subproblem and an easy subproblem, solved with two types of parameters. This structure suits public-key (asymmetric) cryptography.
  \item If step 3 is not possible, find the single parameter that solves the problem. That parameter is the symmetric key.
\end{enumerate}

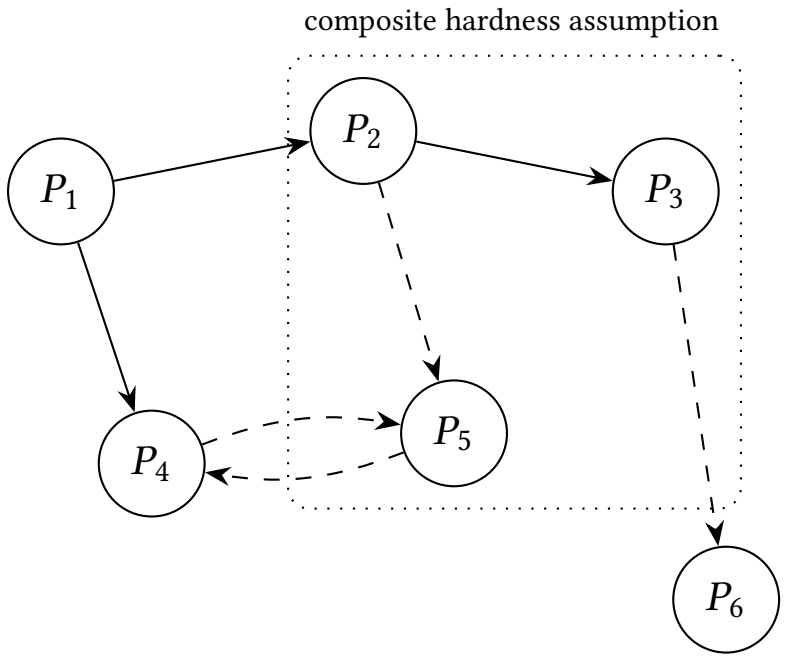
\begin{figure}[t]
\centering
\begin{tikzpicture}[font=\small, >=Stealth,
  v/.style={draw, circle, minimum size=7mm, inner sep=0pt}]
\node[v] (p1) at (0,1.8) {$P_1$};
\node[v] (p2) at (2.0,2.2) {$P_2$};
\node[v] (p3) at (4.0,1.8) {$P_3$};
\node[v] (p4) at (0.6,0) {$P_4$};
\node[v] (p5) at (2.6,0.2) {$P_5$};
\node[v] (p6) at (4.4,-0.9) {$P_6$};
\draw[->] (p1) -- (p2);
\draw[->] (p2) -- (p3);
\draw[->] (p1) -- (p4);
\draw[->, dashed] (p2) -- (p5);
\draw[->, dashed] (p3) -- (p6);
\draw[->, dashed, bend left=15] (p4) to (p5);
\draw[->, dashed, bend left=15] (p5) to (p4);
\node[draw, dotted, rounded corners, fit=(p2)(p3)(p5), inner sep=4pt] (sub) {};
\node[font=\scriptsize, anchor=south west] at ([xshift=0pt]sub.north west) {composite hardness assumption};
\end{tikzpicture}
\caption{Abstract illustration of a problem graph. Solid arrows: the source is harder than the destination. Dashed arrows: the source depends on the destination for its hardness. $P_4$ and $P_5$ form a cycle. The dotted outline is a subgraph used as a composite hardness assumption. Vertices are generic problems.}
\Description{A graph with six labeled vertices, some solid arrows and some dashed arrows, a two-way dashed pair forming a cycle, and a dotted outline around three vertices labeled composite hardness assumption.}
\label{fig:graph}
\end{figure}

\paragraph{Method 2: generative mathematics with a problem graph.}
\begin{enumerate}
  \item Build a \emph{problem graph} whose vertices are problems and whose edges are relations. Two edge types share one graph: ``is harder than'' and ``depends on for its hardness''. The graph may contain cycles, for example from reused subproblems or mutual equivalence.
  \item Form a \emph{lattice of problems}: a partial order with meets and joins~\cite{davey2002}. The word ``lattice'' here has no connection to lattice-based mathematics or lattice-based cryptography.
  \item Use a subgraph of problems, or a lattice, as the problem for public-key or symmetric-key cryptography.
\end{enumerate}
The problem graph of this method relates problems to each other and is used to discover problems. It is distinct from the hardness assumptions graph of the model, which connects a goal to the problem it rests on. A problem or subgraph selected by the method is recorded in the latter.
A subgraph can represent the composite hardness assumption for a specific algorithm or for its parts. Figure~\ref{fig:graph} gives an abstract illustration.

\subsection{Generating the cryptographic algorithm}
\label{sec:generation}
This subsection gives the detailed process by which the copilot generates a cryptographic algorithm. It has nineteen steps. Each step is carried out by agents determined by the master agents (Section~\ref{sec:mas}), and each generated algorithm follows the model of cryptography artifacts~\cite{kundu2026modelcryptographyartifacts}. The five-step pipeline of Section~\ref{sec:details} is the overview of this process.

\paragraph{Information in the request.}
The user may give only a simple input, on the goals and the type of data needed. The agents then generate everything else. If the user gives more information, it is used as the user directs: as a requirement of higher priority, as guidance, or with no priority. The user may give any of the following; the generative process may generate any item that is missing.
\begin{itemize}
  \item Whether the purpose is only entropy, or the protection of some data or entity, such as providing a root of trust.
  \item The kind of data or message to be protected and its structure.
  \item Whether confidentiality, integrity or authenticity is to be protected, or a combination of confidentiality with integrity or authenticity.
  \item If the requirement is only entropy or key generation, the security and performance requirements.
  \item The threat model, and what is trusted and what is not.
  \item The requirements on key sizes, performance, and security against classical computing, quantum computing or AI.
  \item Whether multiple lengths of the security parameters are to be supported.
  \item Whether the algorithm is malleable or non-malleable.
  \item The type of algorithm, symmetric or asymmetric.
  \item Known and practical use cases.
  \item The computational context and the systemic context in which the algorithm will be deployed, and how it is to be implemented and run. This is taken into account in the design; implementations themselves remain outside the scope of this paper.
\end{itemize}

\paragraph{Methods for an encryption goal.}
For an encryption goal the copilot generates the encryption and decryption methods and, for symmetric-key encryption, a key-generation method.
\begin{itemize}
  \item \textsf{GenKey}: for symmetric-key encryption, a technique that generates the key.
  \item \textsf{Encrypt}: a technique that takes a message \(m\) and the encryption key \(k_e\) and produces a ciphertext \(c\).
  \item \textsf{Decrypt}: a technique that takes the ciphertext \(c\) and the decryption key \(k_d\) and recovers the message \(m\).
\end{itemize}
For symmetric-key encryption the two keys are identical, so \(k_e\) and \(k_d\) are the same key. For public-key encryption they differ, which matches the structure of Method~1 in which a problem has a hard and an easy subproblem.

\paragraph{Methods for a digital-signature goal.}
For a digital-signature goal the copilot generates a \textsf{Sign} method and a \textsf{Verify} method. \textsf{Sign} produces a signature on a message, and \textsf{Verify} checks the signature on a message.

\paragraph{Methods for an integrity goal by hashing.}
For a goal of integrity by hashing, the copilot generates a \textsf{Hash} method, which produces a hash of a message, and a \textsf{Verify} method, which checks a message against its hash.

\paragraph{Methods for a signcryption goal.}
For a goal that combines confidentiality with authenticity, the copilot generates the methods of signcryption: \textsf{Signcrypt} and \textsf{Unsigncrypt}.

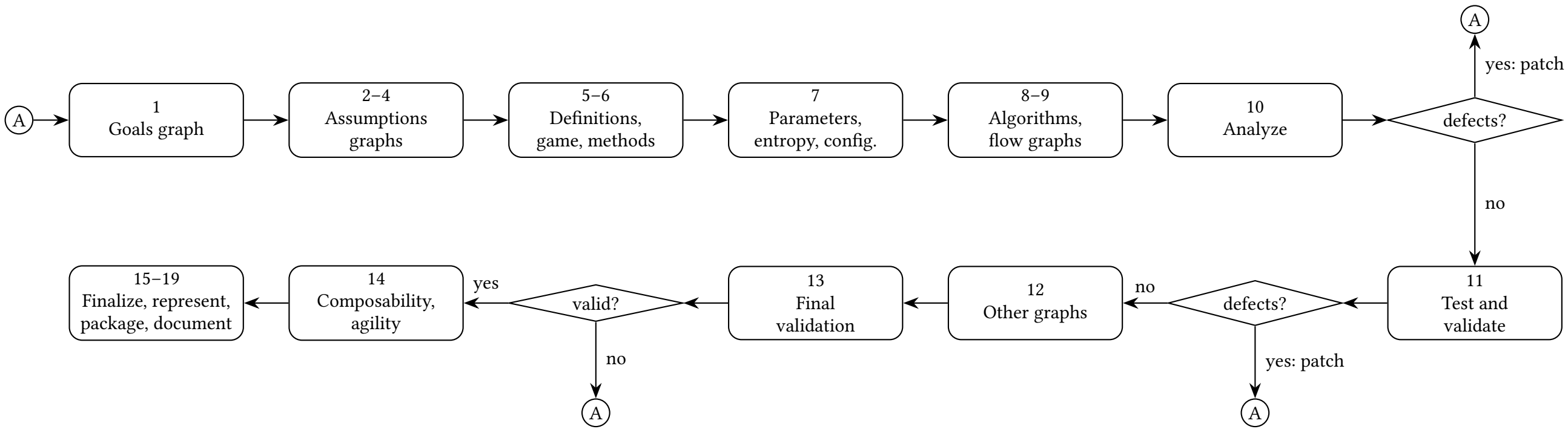
\begin{figure*}[t]
\centering
\begin{tikzpicture}[font=\scriptsize, >=Stealth, node distance=3mm,
  st/.style={draw, rounded corners, align=center, minimum width=1.9cm, minimum height=8mm, inner sep=2pt},
  dc/.style={draw, diamond, aspect=2, align=center, inner sep=0pt, minimum width=1.9cm},
  cn/.style={draw, circle, inner sep=1pt}]
\node[st] (s1) at (0,0) {1\\Goals graph};
\node[st] (s2) at (2.4,0) {2--4\\Assumptions\\graphs};
\node[st] (s3) at (4.8,0) {5--6\\Definitions,\\game, methods};
\node[st] (s4) at (7.2,0) {7\\Parameters,\\entropy, config.};
\node[st] (s5) at (9.6,0) {8--9\\Algorithms,\\flow graphs};
\node[st] (s6) at (12.0,0) {10\\Analyze};
\node[dc] (d1) at (14.4,0) {defects?};
\node[cn] (a1) at (-1.5,0) {A};
\draw[->] (a1)--(s1); \draw[->] (s1)--(s2); \draw[->] (s2)--(s3); \draw[->] (s3)--(s4); \draw[->] (s4)--(s5); \draw[->] (s5)--(s6); \draw[->] (s6)--(d1);
\node[cn] (b1) at (14.4,1.1) {A};
\draw[->] (d1) -- node[right] {yes: patch} (b1);
\node[st] (t1) at (14.4,-2.0) {11\\Test and\\validate};
\node[dc] (d2) at (12.0,-2.0) {defects?};
\node[st] (t2) at (9.6,-2.0) {12\\Other graphs};
\node[st] (t3) at (7.2,-2.0) {13\\Final\\validation};
\node[dc] (d3) at (4.8,-2.0) {valid?};
\node[st] (t4) at (2.4,-2.0) {14\\Composability,\\agility};
\node[st] (t5) at (0,-2.0) {15--19\\Finalize, represent,\\package, document};
\draw[->] (d1) -- node[right] {no} (t1);
\draw[->] (t1)--(d2); \draw[->] (d2) -- node[above] {no} (t2); \draw[->] (t2)--(t3); \draw[->] (t3)--(d3); \draw[->] (d3) -- node[above] {yes} (t4); \draw[->] (t4)--(t5);
\node[cn] (b2) at (12.0,-3.2) {A};
\draw[->] (d2) -- node[right] {yes: patch} (b2);
\node[cn] (b3) at (4.8,-3.2) {A};
\draw[->] (d3) -- node[right] {no} (b3);
\end{tikzpicture}
\caption{Control flow of the generation algorithm. The circles marked A connect back to the start of the loop, at step 1.}
\Description{A flow chart in two rows. Steps 1 to 10 run left to right, followed by a decision on defects, which on yes patches and returns to step 1. The second row runs right to left: test and validate, a decision on defects, other graphs, final validation, a decision on whether the result is valid, composability and agility, and finally finalize, represent, package and document.}
\label{fig:genflow}
\end{figure*}

\paragraph{The generation algorithm.}
Algorithm~\ref{alg:generation} gives the nineteen steps as pseudocode, and Figure~\ref{fig:genflow} shows its control flow. The number in parentheses at the start of a line is the step number.

\begin{algorithm}[!tbp]
\caption{Generation of a cryptographic algorithm (steps 1--19).}
\label{alg:generation}
\footnotesize
\begin{algorithmic}[1]
\Require Request $R$ with at least the goals and the type of data; any further information is optional
\Ensure Finalized algorithm, its graphs, package and documentation
\State Collect the information in $R$; generate any item that is missing
\Repeat
  \State (1) Build the goals graph, including performance and policy goals, quantum-safety and AI-safety subgoals, and the deployment context
  \State (2) From the goals graph, further user information and retrieval, build the hardness assumptions graph (first version)
  \State (3) From the threat model and the trust model, build the threat assumptions graph and the trust assumptions graph
  \State (4) From the assumptions graphs, user information on mathematical problems and retrieval, complete the hardness assumptions graph, including computational or information-theoretic hardness
  \State (5) From steps 1--4, generate the formal definitions of the required methods and the adversarial game with the formal definition of security
  \State (6) Derive the methods from the formal definitions
  \State (7) Select the parameter set, the entropy source and the configuration, and record them in the goals graph, the configuration and the dependency graph
  \ForAll{methods}
    \State (8) Generate the algorithm of the method
    \State (9) Generate the data flow graph and the control flow graph of the method
  \EndFor
  \State (10) Analyze the result
  \If{defects are found}
    \State Patch the defects; \textbf{continue} from the first step
  \EndIf
  \State (11) Test and validate
  \If{defects are found}
    \State Patch the defects; \textbf{continue} from the first step
  \EndIf
  \State (12) Generate the other graphs: the primitive composition graph and the dependency graph
  \State (13) Validate against the goals and requirements, including the performance goals
\Until{the result is validated}
\State (14) Determine whether the algorithm is composable, in which contexts it can be used in a hybrid manner, and whether it can be used in a crypto-agile environment as a candidate cryptography artifact
\State (15) Finalize the algorithm and all the graphs generated
\State (16) Represent the algorithm in the model of cryptography artifacts
\If{metadata is not available}
  \State (17) Generate the metadata
\EndIf
\State (18) Package the artifact and its specification, not code, as files with queryable metadata
\State (19) Generate the documentation covering all aspects of the model: description, specification, graphs, configurations including the entropy source, provenance and test results, and fitness aspects
\end{algorithmic}
\end{algorithm}

\paragraph{Description of the algorithm.}
The algorithm starts by collecting the information in the request and generating any item that is missing. The main loop then builds the artifacts in the order of the steps. The quantum-safety and AI-safety requirements are subgoals of the goals graph; they influence the assumptions but are not the same as the assumptions. The loop builds: the goals graph, the assumptions graphs, the formal definitions and game, the methods, the parameter set, entropy source and configuration, and the algorithm of each method with its data flow and control flow graphs. Two conditions can send the loop back to its first step. If the analysis (step 10) finds defects, or if testing and validation (step 11) finds defects, the patching system addresses the defects and the loop repeats from step 1. After testing, the other graphs are generated and the result is validated against the goals, requirements and performance goals (steps 12 and 13). If the result is not validated, the loop repeats. When it is validated, the algorithm is checked for composability, hybrid use and crypto agility, finalized together with its graphs, represented in the artifact model, given metadata if none exists, packaged and documented.

\paragraph{Example.}
Suppose the request asks for a symmetric-key algorithm for the confidentiality of messages of a fixed structure, to be secure against a CRQC, with two security-parameter lengths and a stated performance goal, where the key store is trusted and the network is not. The goals graph (step 1) has the confidentiality goal, a quantum-safety subgoal, a performance goal and the deployment context. The assumptions graphs (steps 2--4) record the untrusted network as a threat, the key store as a trust assumption, and the hard problems that the hardness assumptions graph connects to the goal. The formal definition and game (step 5) state what confidentiality means against the adversary, and the methods (step 6) are \textsf{GenKey}, \textsf{Encrypt} and \textsf{Decrypt}. Step 7 selects the two parameter sets, an entropy source for \textsf{GenKey} and a configuration. Steps 8 and 9 generate each method and its flow graphs. If analysis or testing finds a defect, the patching system fixes it and the loop repeats. Once final validation against the goals and performance goal succeeds, the algorithm is checked for composability and agility, finalized, represented in the artifact model, packaged and documented. The example is illustrative; it does not name an algorithm that has been generated.

\subsection{Knowledge: retrieval and fine-tuned models}
The system processes cryptography, mathematics and related topics: research articles, publications, books and blogs, through retrieval-augmented generation~\cite{lewis2020rag}. The retrieval store also contains a \emph{whitelist} and a \emph{blacklist} of mathematical problems and assumptions that may serve as sources of assumptions. The lists are kept as the directed problem graph described above, so a subgraph of the whitelist can be selected as a composite assumption. The models may be fine-tuned on datasets of cryptographic algorithms, with hyper-parameter tuning, and the generation and validation roles may be filled by multi-agent systems~\cite{guo2024multiagent}.

\subsection{Control-flow verification and composition}
A reinforcement-learning-based model~\cite{sutton2018} operates on the evolving control flow graph of the algorithm being generated, during or after generation. It determines whether the graph has correct paths according to the stated properties and rules. The control flow graph shows how the algorithm executes; the graphs of the model~\cite{kundu2026modelcryptographyartifacts} show what it is for, what it rests on and what it is made of, and are used in addition (Section~\ref{sec:testing}). We keep this component conceptual and do not specify a reward. Separately, an AI model can classify or predict whether two or more cryptographic algorithms or protocols can be used together securely with respect to their security properties.

\subsection{Testing, proving and validation}
\label{sec:testing}
Candidates are tested automatically. Automated theorem proving, including AI-based theorem proving~\cite{li2024dltp}, proves the algorithm or protocol and its security, in the spirit of computer-aided cryptography~\cite{barbosa2021}; we stay tool-neutral. AI-based testing~\cite{wang2023testing} complements it. Bugs are fixed automatically or with a human. Validation also comes from human cryptography experts and from AI agents that act as human attackers or cryptanalysts. An AI model can generate and simulate an adversarial model and can carry out cryptanalysis on one or more algorithms.

\paragraph{Consistency checks across the graphs.}
The graphs of a candidate describe one artifact from different sides, so they must agree~\cite{kundu2026modelcryptographyartifacts}. At the algorithm level we check that every hard problem and configured hard problem used by the primitive composition graph appears in the hardness assumptions graph, and that every such node is reachable from a goal in the goals graph. We also check that every assumption in the threat assumptions graph and the trust assumptions graph applies to a node that exists in the graphs it refers to. A violation indicates a missing or undocumented element. For example, an algorithm that generates keys but states no entropy assumption, or has no entropy source in the dependency graph, indicates an assumption or dependency that has not been stated. These checks run with the other validations and must converge with them.

\paragraph{Recording the outcome.}
The model records the results of testing, whether each component is quantum-safe, and the state of AI-based cryptanalysis against the artifact with the date of the record~\cite{kundu2026modelcryptographyartifacts}. The security states of the model (secure, trusted, weak, vulnerable, weakened and compromised), which adapt the security states of network devices~\cite{kundu2017securityanalyticsnetworkflow}, give a vocabulary for reporting the outcome of validation. The AI models and agents used as validators are dependent artifacts of the model, with their own lifecycle.

\subsection{Explainability}
The model explains and reasons about why certain statements were added to the algorithm, how key material is used, and why the algorithm is secure against a given type of adversarial model. The explanations support the human team in the copilot mode and give reviewers a basis for challenge.

\subsection{Key material and configurations}
\label{sec:keymaterial}
AI models or agents select the properties of key material: its length, the types, amount and sources of entropy. Any operation on entropy or random numbers is based on the security of those random numbers. Given an algorithm or protocol, the system also generates its configurations and the constraints on its key material. In the generation process this is step~7 (Section~\ref{sec:generation}): the entropy source is recorded as a dependent artifact in the dependency graph and the parameter set as configuration.

\subsection{Threat-driven generation and hardening}
The input may include threats and vulnerabilities in existing algorithms and systems, and a forensic analysis of an algorithm after a cryptanalytic attack. The system then either generates a new algorithm or hardens an existing one (Scenario~B of Section~\ref{sec:example}). Threats are recorded in the threat assumptions graph. If the confidence in a hard problem changes after an attack, the hardness assumptions graph traces the change to the goals that rest on that problem~\cite{kundu2026modelcryptographyartifacts}. The security state of an artifact carries to the artifacts that depend on it along the dependency graphs, so the graphs list the artifacts that a weakened assumption affects.

\subsection{Protocols and ciphersuites}
\label{sec:protocols}
Because the scope is algorithms, protocols and ciphersuites are treated as extensions built from validated algorithms. The composition classifier above is the first step toward such an extension. In the model, a protocol is composed of primitives, algorithms and other protocols (protocol composition graph) and is used by parties (protocol interaction graph), and a ciphersuite is composed of algorithms, protocols and other protocols (ciphersuite composition graph), from which its dependency graph is derived~\cite{kundu2026modelcryptographyartifacts}.

\section{Generation with a Multi-Agent Framework}
\label{sec:mas}

\begin{figure*}[t]
\centering
\begin{tikzpicture}[font=\small, >=Stealth,
  ag/.style={draw, circle, minimum size=5.5mm, inner sep=0pt, font=\scriptsize},
  ms/.style={draw, circle, minimum size=7mm, inner sep=0pt, font=\scriptsize, fill=gray!15},
  sys/.style={draw, rounded corners, inner sep=6pt}]
\node[ms] (gm) at (0,1.6) {M};
\node[ag] (g1) at (-1.2,0.5) {};
\node[ag] (g2) at (0,0.5) {};
\node[ag] (g3) at (1.2,0.5) {};
\node[ag] (g4) at (-0.6,-0.7) {};
\node[ag] (g5) at (0.6,-0.7) {};
\draw (gm)--(g1); \draw (gm)--(g2); \draw (gm)--(g3);
\draw (g1)--(g4); \draw (g2)--(g4); \draw (g2)--(g5); \draw (g3)--(g5); \draw (g4)--(g5);
\begin{scope}[on background layer]
\node[draw, dashed, rounded corners, fit=(g2)(g4)(g5), inner sep=3pt] {};
\node[sys, fit=(gm)(g1)(g3)(g4)(g5), label={[font=\small]above:Generation multi-agent system}] (gs) {};
\end{scope}
\node[ms] (vm) at (6.3,1.6) {M};
\node[ag] (v1) at (5.1,0.5) {};
\node[ag] (v2) at (6.3,0.5) {};
\node[ag] (v3) at (7.5,0.5) {};
\node[ag] (v4) at (5.7,-0.7) {};
\node[ag] (v5) at (6.9,-0.7) {};
\draw (vm)--(v1); \draw (vm)--(v2); \draw (vm)--(v3);
\draw (v1)--(v4); \draw (v2)--(v4); \draw (v2)--(v5); \draw (v3)--(v5);
\begin{scope}[on background layer]
\node[sys, fit=(vm)(v1)(v3)(v4)(v5), label={[font=\small]above:Testing and validation multi-agent system}] (vs) {};
\end{scope}
\node[ms] (pm) at (12.6,1.6) {M};
\node[ag] (p1) at (11.4,0.5) {};
\node[ag] (p2) at (12.6,0.5) {};
\node[ag] (p3) at (13.8,0.5) {};
\node[ag] (p4) at (12.0,-0.7) {};
\draw (pm)--(p1); \draw (pm)--(p2); \draw (pm)--(p3);
\draw (p1)--(p4); \draw (p2)--(p4);
\begin{scope}[on background layer]
\node[sys, fit=(pm)(p1)(p3)(p4), label={[font=\small]above:Patching multi-agent system}] (ps) {};
\end{scope}
\draw[->, thick] (gs.east) -- node[above, font=\scriptsize] {candidate} (vs.west);
\draw[->, thick] (vs.east) -- node[above, font=\scriptsize] {issues} (ps.west);
\draw[->, thick] (ps.south) -- ++(0,-1.0) -| ([xshift=3mm]vs.south);
\node[font=\scriptsize, anchor=north] at ($(ps.south)+(-3.1,-1.0)$) {patched artifact, validated again};
\end{tikzpicture}
\caption{Three multi-agent systems. In each, a master agent M determines the graph of agents. In the generation system a subgraph of the agents (dashed) carries out the generation process. Validation and patching repeat until the results converge.}
\Description{Three boxes, each with a master agent connected to a small graph of agents: generation, testing and validation, and patching. Arrows lead from generation to validation labeled candidate, from validation to patching labeled issues, and from patching back to validation labeled patched artifact, validated again.}
\label{fig:mas}
\end{figure*}
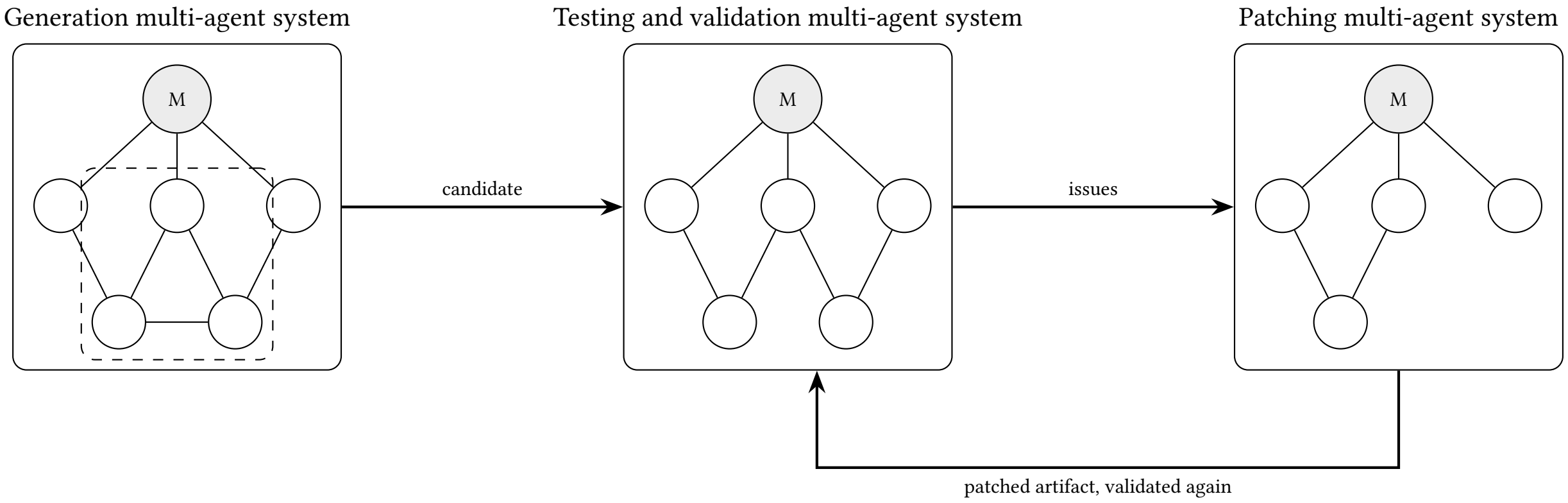

This section describes how the generation process of Section~\ref{sec:generation} is carried out by multi-agent systems~\cite{guo2024multiagent}. Three multi-agent systems work together (Figure~\ref{fig:mas}). They follow the nineteen steps of Section~\ref{sec:generation} and the model of cryptography artifacts~\cite{kundu2026modelcryptographyartifacts}, and they generate the algorithm.

\begin{table*}[!t]
\caption{The nineteen steps of Section~\ref{sec:generation} and the multi-agent system that carries them out.}
\label{tab:stepsmas}
\small
\begin{tabular}{@{}L{1.1cm}L{3.2cm}L{11.8cm}@{}}
\toprule
\textbf{Steps} & \textbf{System} & \textbf{What the agents do} \\
\midrule
1 & Generation & Interpret the request, obtain missing information from the user, and build the goals graph, including performance, policy, quantum-safety and AI-safety goals and the deployment context \\
2--4 & Generation & With retrieval, build the hardness assumptions graph, the threat assumptions graph and the trust assumptions graph, and complete the hardness assumptions graph with computational or information-theoretic hardness and the mathematical problems given by the user \\
5--6 & Generation & Generate the formal definitions and the adversarial game, and derive the methods from them \\
7 & Generation & Select the parameter set, the entropy source and the configuration, and record them in the goals graph, the configuration and the dependency graph \\
8--9 & Generation & Generate the algorithm of each method and its data flow and control flow graphs, with the reinforcement-learning-based check on the control flow graph of Section~\ref{sec:details} \\
10 & Generation, with patching & Analyze the result; repeat steps 1--10 if needed; the patching system addresses the defects found \\
11 & Validation, with patching & Test and validate; repeat steps 1--11 if needed; the patching system addresses the defects found \\
12 & Generation & Generate the primitive composition graph and the dependency graph \\
13--14 & Validation & Validate the result against the goals, requirements and performance goals; determine composability, hybrid use and use in a crypto-agile environment \\
15--19 & Generation & Finalize the algorithm and the graphs, represent the algorithm in the artifact model, generate the metadata, package the artifact and its specification, and generate the documentation \\
\bottomrule
\end{tabular}
\end{table*}

\paragraph{Generation multi-agent system.}
A group of agents organized in a graph generates the artifact. One or more \emph{master agents} determine the agents and the graph autonomously, for the request at hand, and for each step. The agents work together, and a subset of them, a subgraph, carries out the generation process of Section~\ref{sec:generation}. This system carries out steps 1--10 and 12 and 15--19.

\paragraph{Testing and validation multi-agent system.}
A second multi-agent system tests and validates the generated algorithm, its assumptions and its other facets~\cite{kundu2026modelcryptographyartifacts}. It carries out steps 11, 13 and 14: testing and validation, final validation against the goals and requirements, and the determination of composability and agility. It performs the correctness checking, AI-based validation, and knowledge-based and human validation of Section~\ref{sec:details}, the consistency checks across the graphs of Section~\ref{sec:testing}, and the quantum-safety validation where required.

\paragraph{Patching multi-agent system.}
A third multi-agent system addresses the patches and issues that arise for the generated artifact, namely the defects found in the analysis (step 10) and in testing and validation (step 11), and returns a patched artifact for validation again. Fixes may be made automatically or with a human, as in the semi-automatic mode.

\subsection{Steps carried out by the agents}
Table~\ref{tab:stepsmas} shows what the agents do in each group of steps, and which system carries them out. The agents of each step are determined by the master agents.

\subsection{Agents, retrieval, learning, and hallucination and bias control}
Each major step may use AI agents, retrieval-augmented generation (RAG)~\cite{lewis2020rag}, and perhaps reinforcement learning~\cite{sutton2018}. Each step may also use mechanisms to detect hallucination and bias and to remediate them (Section~\ref{sec:discussion}).

\section{Related Work}
\label{sec:related}

\paragraph{Machine learning and cryptography, early work.}
Rivest's 1991 survey related the two fields and the ways each could influence the other~\cite{rivest1991}. Alani later surveyed machine-learning applications to cryptography and cryptanalysis~\cite{alani2019} and studied neural cryptanalysis of DES and Triple-DES~\cite{alani2012}. Abadi and Andersen showed that neural networks can learn to protect communications from a neural adversary~\cite{abadi2016}.

\paragraph{ML and AI cryptanalysis.}
Section~\ref{sec:aisafe} covers the neural-distinguisher, LWE, side-channel and LLM-agent lines, and the 2026 AI-found attacks. This work is attack-side. Generative cryptography uses attackers as validators of newly generated algorithms.

\paragraph{Computer-aided cryptography, AI theorem proving and testing.}
Computer-aided cryptography applies formal tools to cryptographic designs, proofs and implementations~\cite{barbosa2021}. Deep-learning methods for theorem proving are surveyed in~\cite{li2024dltp}, and LLM-based software testing in~\cite{wang2023testing}. These works verify or test algorithms that already exist.

\paragraph{Generative and search-based design.}
Evolutionary computation has been used to design Boolean functions with strong cryptographic properties, with plans to combine it with theory of cellular automata~\cite{ascone2025evolutionary}. LLMs have been used inside cryptographic constructions, for example to hide ciphertext in chat text~\cite{gligoroski2025chat}. Neither generates a complete algorithm from a goal through assumptions and problems.

\paragraph{Security of LLM-generated cryptographic code.}
Benchmarks and studies measure vulnerabilities in LLM-generated cryptographic code~\cite{manolov2026cipher,elsayed2026rust} and study LLM-based detection of cryptographic API misuse~\cite{xia2024cryptomisuse}. They concern implementations; our scope excludes them.

\paragraph{A model of cryptography artifacts.}
Our companion work models cryptography artifacts, together with the artifacts they depend on, by facets, graphs, a lifecycle and a packaging~\cite{kundu2026modelcryptographyartifacts}. We use that model to represent the artifacts that the generation process takes in and produces.

\section{Discussion}
\label{sec:discussion}

\subsection{Hallucination}
Generative models produce output that is plausible but incorrect, nonsensical or ungrounded; hallucinated output can even look correct~\cite{rahman2024codehallucination}. The authors' earlier work on code shows that such behavior is pervasive and can be triggered without access to the model's parameters~\cite{rahman2024codehallucination}. Dasu et al. study prompts that are impossible by theorem or that name non-existent entities, where the grounded response is to refuse~\cite{dasu2026refusingimpossibletaxonomybenchmark}. SPLASH studies security hallucinations: code that passes functional tests yet fails security tests, produced with high confidence and reproduced across independent samples, so that detectors based on variation in the output can miss it~\cite{rahman2026splashcontrastiveauditpressure}.

In generative cryptography the same risk applies to every artifact the models produce: a candidate algorithm, a claimed property, a proof step, an assumption, or a cited result. Because consistent errors can escape variation-based detection, the pipeline relies on grounding and on independent validation rather than on the generator's own confidence. Retrieval over the literature grounds claims, automated theorem proving checks proof steps, multi-agent and adversarial validation and human experts challenge results, and explanations expose the reasoning for review. These are the techniques the design already suggests; we propose no further mitigation here. More work is needed on estimating how often hallucination occurs in generated cryptographic artifacts and on how to mitigate it.

Related work on detecting hallucination falls in three areas. For \emph{code}, taxonomies and benchmarks include HalluCode, CodeHalu and CodeMirage, and a survey covers taxonomies, benchmarks and mitigation~\cite{liu2024halucode,tian2024codehalu,agarwal2024codemirage,lee2025hallsurvey}. For \emph{mathematics}, work includes zero-resource detection with a mathematical-reasoning dataset, self-consistency over reasoning steps, fine-grained step-level detection, and a survey of mathematical reasoning in LLMs~\cite{muhammed2025selfcheckagent,liu2025selfconsistency,li2024fgprm,amjad2026mathsurvey}. For \emph{cryptography}, studies of LLMs on cryptographic code note hallucination and unreliability as obstacles~\cite{xia2024cryptomisuse}. In the works we surveyed, we did not find methods for detecting hallucinated properties of newly generated cryptographic algorithms; our search was not exhaustive.

\subsection{Bias}
Bias in any step of the generation process should be avoided or mitigated. The steps include interpreting the goal, selecting assumptions, selecting problems, generating algorithms, and choosing validators. Bias can enter through the training data of the models, through the retrieval corpus, and through the whitelist and blacklist of problems. Biases of large language models are surveyed in~\cite{gallegos2024bias}, and the authors' earlier work lists code fairness and bias among the behaviors LLMs show when generating code~\cite{rahman2024codehallucination}. The mechanisms already in the design help to expose and counter such effects: explanations show why a choice was made, and independent agents and human experts validate the result.

\subsection{Operating modes and the role of humans}
The framework runs in an automatic mode or in a semi-automatic mode in which it acts as a crypto copilot (Section~\ref{sec:overview}). Humans can enter at several points: they can supply parameter sizes, goals, assumptions or problems as inputs; they establish the hardness of an assumption whose complexity class is unknown, together with other agents (Section~\ref{sec:quantum}); they validate the candidate as human experts (Section~\ref{sec:details}); and they fix defects together with the patching system (Section~\ref{sec:mas}). The explanations of the model support them in each of these roles.

\subsection{Relation to migration and to AI-based cryptanalysis}
The model of cryptography artifacts~\cite{kundu2026modelcryptographyartifacts} is motivated by developments that also motivate this work. For the migration to post-quantum cryptography, the pipeline produces candidates for a quantum-safety requirement and records, per component, whether they are quantum-safe (Section~\ref{sec:quantum}). For AI-based cryptanalysis, the hardness assumptions are explicit, so a change in confidence in one problem can be traced to the goals that rest on it, and the state of AI-based attacks is recorded with its date (Section~\ref{sec:aisafe}). Assumptions can weaken: the July 2026 report on HAWK (Section~\ref{sec:quantum}) is an example. The framework treats such a change as an input to hardening (Section~\ref{sec:details}).

\subsection{Extension to protocols and ciphersuites}
The scope here is algorithms. Extending the pipeline to protocols and ciphersuites requires, in addition, composition of validated algorithms, for which the classification of secure combinations is the starting point.

\section{Limitations}
\label{sec:limitations}

\paragraph{A conceptual work.}
This paper is conceptual. It presents the idea, its structure and its components, and reports no implementation and no experimental evaluation. We make no claim that the pipeline has generated a secure algorithm.

\paragraph{Scope.}
The paper covers algorithms, extendable to protocols and ciphersuites. Implementations are out of scope, and side-channel considerations appear only as design-level properties; the deep-learning side-channel attacks in the survey are context.

\paragraph{Definitions and criteria.}
No formal definition of AI-safe cryptography exists. The \BQP-relative criterion is a screening criterion, not a guarantee. Novelty is defined as not being a trivial derivative or an isomorph of an existing algorithm, and judging this in practice is an open task.

\paragraph{The multi-agent framework.}
The multi-agent framework of Section~\ref{sec:mas} is described conceptually. The paper does not specify the agent roles, the number of agents, how the master agents determine the graph of agents, or how the agents communicate, and it does not specify when validation and patching are deemed to have converged. No cost or efficiency claim is made.

\paragraph{Items generated for a request.}
If an element of the request is missing, the generative process may generate it (Section~\ref{sec:mas}). Such an element, for example a threat model or an adversarial game, was not stated by the requester and is as exposed to hallucination and bias as any other output.

\paragraph{Estimating and mitigating hallucination and bias.}
We name mechanisms that the design already provides. More work is needed on estimating hallucination and bias in generated cryptographic artifacts and on how to mitigate them (Section~\ref{sec:discussion}).

\paragraph{Goals covered.}
The methods of Section~\ref{sec:generation} are given for encryption (with a key-generation method for symmetric-key encryption), digital signatures, integrity by hashing and signcryption. For a goal that is only entropy or key generation, the request gives the security and performance requirements, and this paper specifies no methods. Other goals are not covered.

\paragraph{Packaging, documentation and deployment.}
Packaging and documentation (steps 18 and 19) cover the algorithm artifact and its specification, not code, and follow the packaging of the model~\cite{kundu2026modelcryptographyartifacts}; file formats are not specified. The deployment context is an input that is taken into account in the design, but the paper does not generate implementations or deployment.

\paragraph{Reliance on a companion model.}
The facets, graphs, consistency checks and states used here come from a model of cryptography artifacts that is itself conceptual; its node and edge definitions are proposals that need to be refined with use~\cite{kundu2026modelcryptographyartifacts}. This paper applies the facets and graphs at the algorithm level only.

\paragraph{Fast-moving evidence.}
Several results we cite are days to weeks old, are preprints or research notes, or have not been independently assessed~\cite{anthropic2026lattice,wang2026mechcrypto,csa2026horizon}. The claim of~\cite{luo2026modulelattice} is unconfirmed. The survey ends at 30~November 2026.

\section{Conclusions}
\label{sec:conclusions}

We introduced generative cryptography, in which AI models generate candidate cryptographic algorithms from a goal, through hardness assumptions and supporting problems, and validate them with agents, retrieval, testing, theorem proving, adversarial AI agents and human experts, either automatically or as a copilot for a human team. We defined the elements of a cryptography artifact, separated quantum-safe from AI-safe requirements, described two methods of generative mathematics, and surveyed ML-based cryptanalysis to November 2026. We described the generation as nineteen steps carried out by three cooperating multi-agent systems for generation, validation and patching. We represented the artifacts of the pipeline with the facets and graphs of a model of cryptography artifacts, and used its consistency checks and security states in validation. Hallucination and bias are risks at every step and need to be addressed in any realization.

\bibliographystyle{ACM-Reference-Format}
\bibliography{main}

\end{document}